\documentclass[lettersize,journal]{IEEEtran}

\usepackage{cite}
\usepackage{amsmath}
\usepackage{algorithm}
\usepackage{algorithmic}
\usepackage{graphicx}
\usepackage{textcomp}
\usepackage[dvipsnames, table]{xcolor}
\usepackage{paralist}
\usepackage[inline]{enumitem}
\usepackage{caption}
\usepackage{pgf}

\usepackage{makecell}
\usepackage{tabu, booktabs}
\usepackage{float}
\usepackage{subcaption}
\usepackage{comment}
\usepackage{todonotes}
\usepackage[breaklinks,colorlinks,bookmarks=true]{hyperref}
\usepackage{csquotes}
\usepackage{soul}
\usepackage{pifont}
\usepackage{multirow}
\usepackage{tcolorbox}
\usepackage{tabularx}
\usepackage{array}
\usepackage{colortbl}
\usepackage{siunitx}
\usepackage{afterpage}
\usepackage{adjustbox}
\usepackage{fancyhdr}
\usepackage{orcidlink}

\definecolor{comp_pos}{HTML}{63B438}
\definecolor{comp_neg}{HTML}{E1564D}
\definecolor{comp_neut}{HTML}{A9AEA6}

\definecolor{magma_darker}{HTML}{fdc38a}
\definecolor{magma_dark}{HTML}{e15666}
\definecolor{magma_light}{HTML}{82247f}
\definecolor{magma_lighter}{HTML}{1f0c43}

\definecolor[named]{xBlue}{HTML}{18647E}
\definecolor[named]{xOrange}{HTML}{FF9B00}
\definecolor[named]{xGray}{HTML}{808080}
\definecolor[named]{xGreen}{HTML}{60B950}
\definecolor[named]{xRed}{HTML}{A30B37}
\definecolor[named]{xDarkBlue}{cmyk}{1,0.58,0,0.21}

\definecolor{cadetblue}{rgb}{0.37, 0.62, 0.63} 
\definecolor{grayish}{rgb}{0.6, 0.6, 0.6} 
\definecolor{redorange}{rgb}{0.91, 0.41, 0.17} 
\definecolor{limegreen}{rgb}{0.5, 0.8, 0.2} 

\hypersetup{
    colorlinks=true,
    linkcolor=xOrange,
    filecolor=magenta,      
    urlcolor=xDarkBlue,
    citecolor=xBlue,
}

\def\BibTeX{{\rm B\kern-.05em{\sc i\kern-.025em b}\kern-.08em
    T\kern-.1667em\lower.7ex\hbox{E}\kern-.125emX}}
    
\ExplSyntaxOn
\DeclareExpandableDocumentCommand{\convertlen}{ O{cm} m }
 {
  \dim_to_decimal_in_unit:nn { #2 } { 1 #1 } cm
 }
\ExplSyntaxOff
\usepackage{gnuplottex}
\usepackage{tikz}
\usepackage{mathtools}

\usetikzlibrary{matrix,calc,positioning,arrows.meta}

\newcommand{\cmark}{\textcolor{green!70!black}{\ding{51}}}
\newcommand{\xmark}{\textcolor{red}{\ding{55}}}

\newcommand*\circled[1]{\tikz[baseline=(char.base)]{\node[shape=circle,fill,inner sep=0.5pt] (char) {\textcolor{white}{#1}};}}

\usepackage{tcolorbox}
\usepackage[normalem]{ulem}

\pgfkeys{
  /pgf/number format/.cd,
  fixed,
  precision=2
}

\newcommand{\improvement}[2]{%
  \pgfmathsetmacro{\ratio}{#2/#1}%
  \pgfmathparse{\ratio>1 ? 1 : 0}%
  \ifnum\pgfmathresult=1
    \textcolor{green!60!black}{$\uparrow$ \pgfmathprintnumber[precision=1]{\ratio}x}%
  \else
    \textcolor{red!80!black}{$\downarrow$ \pgfmathprintnumber[precision=1]{\ratio}x}%
  \fi
}

\newcommand{\costImprovement}[2]{%
  \pgfmathsetmacro{\ratio}{#1/#2}%
  \pgfmathparse{\ratio>1 ? 1 : 0}%
  \ifnum\pgfmathresult=0
    \textcolor{red!80!black}{{\bfseries\boldmath$\uparrow$~\pgfmathprintnumber[precision=1]{\ratio}x}}%
  \else
    \textcolor{green!60!black}{{\bfseries\boldmath$\downarrow$~\pgfmathprintnumber[precision=1]{\ratio}x}}%
  \fi
}

\begin{document}

\title{ToolAssist:  An Edge-First Function Calling Framework for Large Language Models with Adaptive Cloud Collaboration}

\author{
  \IEEEauthorblockN{Varatheepan~Paramanayakam\,\orcidlink{0009-0000-1982-9693}, Aikaterini Maria Panteleaki\,\orcidlink{0009-0005-7827-8875}, Iraklis Anagnostopoulos\,\orcidlink{0000-0003-0985-3045}}~\\
\IEEEauthorblockA{School of Electrical, Computer and Biomedical Engineering, Southern Illinois University, Carbondale, IL, U.S.A.}
\IEEEauthorblockA{Email: \{varatheepan, aikaterinimaria.panteleaki, iraklis.anagno\}@siu.edu}
}

\maketitle


\begin{abstract}
Agentic systems enable large language models (LLMs) to solve complex tasks through function calling, but deploying them efficiently on edge devices remains challenging. Small LLMs suffer from low accuracy, while cloud-based solutions incur high cost and latency. Existing approaches improve tool selection or rely on cloud assistance, but they treat execution as static, ignoring variations in query structure and model capability. In this work, we present ToolAssist, an adaptive runtime for edge-first function calling that explicitly models execution structure and dynamically decides between local and cloud-assisted execution. ToolAssist combines tool sequence prediction with a competence-aware decision mechanism that estimates whether a query can be reliably executed on the edge, and a continuous update process that refines these estimates based on runtime feedback. This closed-loop design allows the system to adapt to changing query distributions and model behavior. Evaluations on BFCL-v2 and GeoEngine using a Jetson AGX Orin demonstrate that ToolAssist improves success rate by up to 22\% and correctness by 5\%, while reducing execution time by 27\% and achieving up to 9.4$\times$ lower cost compared to cloud-only approaches. These results show that adaptive execution, rather than static orchestration, is key to enabling efficient and reliable function calling on resource-constrained edge platforms.
\end{abstract}

\thispagestyle{fancy}
\fancyhead{}
\rhead{}
\lhead{}
\chead{{\footnotesize Accepted for publication at the 21st International Conference on Compilers, Architectures, and Synthesis for Embedded Systems(CASES 2026)}}
\renewcommand{\headrulewidth}{0.4pt}


\section{Introduction}\label{sec:intro}

Artificial intelligence has evolved rapidly with the emergence of increasingly capable Large Language Models (LLMs). Recent developments in agentic systems~\cite{huang2024understanding} and function-calling capabilities~\cite{qin2025meta} have expanded LLMs into interactive decision-making engines that operate across diverse domains. At the same time, the introduction of small-scale LLMs~\cite{yang2025qwen3} has brought these capabilities to resource-constrained edge devices, offering benefits such as reduced bandwidth usage, improved privacy, and lower operational cost compared to cloud-scale models. These advantages make edge deployment attractive for latency-sensitive and privacy-aware applications, where continuous interaction with remote services is undesirable. However, despite these benefits, small LLMs remain significantly weaker in general-purpose reasoning and often fail on complex tasks without domain-specific finetuning. More importantly, their limitations extend beyond reasoning accuracy; they also struggle to reliably organize and execute structured actions, such as composing and invoking sequences of tools required to complete real-world tasks.

Cloud-scale LLMs, in contrast, demonstrate strong generalization and can handle sophisticated tasks across multiple modalities~\cite{chang2024survey}. Their increasing size typically correlates with higher computational demands, elevated power consumption, and greater cost. As LLM adoption grows, users increasingly submit large and multi-modal inputs, making network bandwidth and token volume critical constraints affecting latency and cost. These challenges have motivated multiple \emph{edge-cloud collaboration frameworks, which exploit the instruction-following ability of small edge models to approximate the performance of larger cloud LLMs}. Most such systems aim to preserve cloud-level accuracy while mitigating bandwidth and cost constraints. LLM collaboration methods span a wide range of techniques, including routing strategies~\cite{mondal2023llms}, speculative decoding~\cite{ye2025jupiter}, multi-agent coordination~\cite{yang2025autohma}, and collaborative retrieval-augmented generation (RAG)~\cite{narayan2025minions}. Despite their differences, many approaches rely on cloud-side oversight. For example, speculative decoding depends on a powerful cloud LLM to verify local predictions, while multi-agent edge-cloud systems often designate cloud agents as supervisors over edge agents. As a result, these systems reduce—but do not eliminate—dependence on the cloud, and their decision policies are often static or only loosely coupled with the actual capabilities of the edge model at runtime.

Function calling introduces an additional layer of complexity. It consists of two key stages:
\begin{inparaenum}[(i)]
\item tool retrieval and
\item tool execution.
\end{inparaenum}
In practical deployments, domain-specific tool pools can become extremely large~\cite{patilberkeley}, making it infeasible to include all tools in the prompt. Retrieval methods therefore select a subset of relevant tools~\cite{liu2024toolace}, yet depending on task complexity, the retrieved set may still contain many plausible candidates. During execution, the LLM must select the correct tool(s) and generate appropriate arguments. While high-end cloud LLMs handle these steps reliably, small edge models struggle~\cite{paramanayakam2025less} in both retrieval and execution. Function-calling tasks also vary widely. Simple tasks may require only one or two independent tools, whereas complex tasks involve multi-step sequences where later calls depend on earlier results. Even with retrieval, these sequential dependencies pose significant challenges for edge LLMs, as they must not only identify the correct tools but also organize them into a valid execution order. In practice, this often leads to cascading failures, where an early mistake invalidates the entire execution. Existing approaches largely treat tool usage as a selection problem, without explicitly modeling execution structure or the ability of the edge model to recover from errors. As a result, collaborative function calling, where a cloud LLM assists or verifies the edge LLM's decisions, becomes necessary to maintain correctness, but at the cost of increased latency, resource usage, and system complexity.

Despite these advances, existing approaches lack a unified runtime framework for function calling under resource constraints. Current methods treat tool usage as retrieval or routing without jointly considering execution structure, plan uncertainty, and edge-model capability~\cite{zhang2025leveraging}. As a result, decisions are often based on static heuristics or partial signals, leading to either excessive reliance on the cloud~\cite{narayan2025minions} or frequent failures during local execution. More importantly, these systems do not explicitly account for resource constraints such as latency, compute cost, and execution overhead, which are central to edge deployments~\cite{kim2025edge}. This creates a fundamental gap: there is no mechanism to reason about how a task should be executed across edge and cloud resources while balancing correctness and system efficiency.

From a system perspective, function calling at the edge is not only a prediction problem but also a decision-making problem. For each query, the system must determine whether the edge model can reliably execute a structured sequence of actions or whether assistance from the cloud is necessary. This decision depends on multiple factors, including task complexity, the reliability of the predicted tool sequence, and the historical performance of the edge model on similar queries. In addition, when cloud assistance is used for function-calling tasks, the cloud can either help identify the necessary tool sequence or handle the entire query using a cloud model, similar to conventional routing approaches. The latter approach exposes internal data to the cloud to a greater extent and can also incur higher monetary cost, particularly when repeated tool-response correction loops are required~\cite{kumi2025governance}. More importantly, unlike standard text-generation tasks or one-shot query-routing decisions, function-calling tasks require constructing a valid execution structure over a predefined set of functions and corresponding input/output schemas. In multi-step settings, tool dependencies and execution order must remain consistent across steps, and an early planning error can propagate and invalidate the entire execution. These characteristics make edge-cloud collaboration for function-calling tasks particularly challenging. Coordinating these factors in a lightweight and adaptive manner remains an open challenge. To address this challenge, we design a runtime that explicitly models execution structure, system uncertainty, and edge capability, enabling informed decisions across edge and cloud resources.

In this work, we introduce \texttt{ToolAssist}, an adaptive runtime system for edge-first function calling under resource constraints. 
ToolAssist views function calling as a structured execution problem and dynamically decides how tasks should be executed across edge and cloud resources. The key idea is to guide execution using an explicit \emph{tool sequence}, instead of presenting the edge model with an unordered pool of tools. To achieve this, ToolAssist predicts a structured sequence of tool calls, evaluates whether the edge LLM can reliably execute it, and selectively escalates to the cloud when necessary. This enables the system to reduce unnecessary cloud usage while maintaining correct execution under varying complexity. Our contributions are as follows:
\begin{inparaenum}
\item[\circled{1}] We introduce a structured formulation of function calling based on explicit tool sequences and auxiliary tool sets, enabling edge LLMs to execute multi-step tasks with reduced ambiguity and lower decision overhead.
\item[\circled{2}] We design a lightweight runtime mechanism that estimates the execution capability of the edge LLM and dynamically decides when to invoke cloud assistance, balancing correctness with latency and compute cost.
\item[\circled{3}] We incorporate an adaptive update process that continuously refines the system's decision policy based on observed execution outcomes, improving reliability over time without retraining.
\end{inparaenum}
Overall, ToolAssist enables efficient and reliable function-calling execution by reducing unnecessary cloud interaction while preserving correctness under resource constraints.

\section{Related Work}\label{sec:related}
Cloud-edge collaboration has been proposed in many recent works. Eco-LLM~\cite{patidar2025orchestration} handles edge-cloud collaboration at the query level by using a co-optimization mechanism that incorporates the execution pipeline and time considerations. VELO~\cite{yao2025enhancing} Framework uses a vector-database assisted approach that finds the optimal decision to use cloud or local database based on Markov Decision Process. However, these methods do not involve function calling, and this is also a static approach that does not change with the query distribution. Some approaches  focus on execution-level optimizations, where the focus is on implementations with lower latency, power efficiency, or other similar metrics that evaluate the system rather than the underlying application. CE-CoLLM~\cite{jin2024collm} proposes a transformer architecture that can be executed as an edge LLM utilizing early exits and also can be used as a cloud one by transferring the remaining processing to the cloud. PerLLM~\cite{yang2024perllm} proposes a scheduling approach that uses edge-cloud architecture with the main focus of increasing the throughput. However, this approach does not evaluate final outcomes of the system in terms of success rates or accuracies. \
Authors in~\cite{hao2024hybrid} proposed a framework that creates draft tokens which will be verified by the cloud LLM. Authors in~\cite{oh2025uncertainty} proposed an approach with the same underlying fundamental, where sampled tokens are rejected and resampled based on a calculated uncertainty. Minions~\cite{narayan2025minions} utilize a mechanism that gets the instructions from the cloud LLM to be executed by the edge LLM. While these techniques do not directly address function calling, they can be potentially adapted to the domain.

Agentic frameworks use task-specific agents and tools to handle complex inter-domain tasks~\cite{zhang2025multi}. The work presented in LiS~\cite{paramanayakam2025less} proposes an approach for fine-tuning-free function retrieval. However, the retrieval depends on the ability of the underlying edge LLM used. Semantic-based retrieval~\cite{qu2024towards,patil2024gorilla}, and instruction tuned networks~\cite{liu2024toolace} have been used in tool retrieval tasks. Gorilla~\cite{patil2024gorilla} and ToolGen~\cite{wang2024toolgen} represent a class of approaches that incorporate API and tool usage capabilities directly into LLMs through fine-tuning. For example, ToolGen integrates tool retrieval and tool invocation into the LLM's generative process through tool-specific tokens, requiring the fine-tuning of an 8B-parameter model (Llama3-8B). While such approaches can achieve effective tool retrieval and invocation, their scalability can be challenged as tool ecosystems grow and diversify, since adapting to evolving tool pools, updated APIs, or new application domains often requires retraining or fine-tuning the underlying LLM. For practical edge deployments involving moderate-sized tool pools~\cite{li2024agent,antonopoulos2025agile}, these adaptation cycles can increase deployment overhead and slow system updates. Therefore, when employing training-based tool retrieval methods on the edge, both retraining cost and deployment overhead should be carefully considered. In contrast, we employ a lightweight LLM-independent transformer model with only 60.5M parameters for tool sequence prediction. Rather than embedding tool knowledge directly within the LLM, the predictor provides structured execution guidance to the local model, enabling faster adaptation and deployment while maintaining low training overhead.

A related line of work addresses \emph{confidence-based query routing}, where a lightweight mechanism decides at runtime whether a query should be handled locally or escalated to a more capable cloud model. HybridLLM~\cite{ding2024hybrid} trains a lightweight encoder to predict routing probabilities based on a quality gap metric, enabling cost-efficient query routing between small and large models. SlimPLM~\cite{tan2024slimproxy} employs a slim proxy model to detect missing knowledge in edge LLMs and triggers cloud retrieval only when local confidence is insufficient, reducing unnecessary cloud calls. CoGenesis~\cite{zhang2024cogenesis} proposes a collaborative framework where a cloud LLM generates high-level plans or logit-based sketches, and a smaller edge model completes the task locally, preserving user privacy through distribution-only collaboration. EcoAgent~\cite{yi2026ecoagent} implements a closed-loop multi-agent system with a cloud-based planner and edge-side execution and verification agents, where execution failures trigger replanning. Pan et al.~\cite{pan2024cloud} provide a broader systems perspective on cloud-edge collaborative LLM services, identifying challenges in privacy-preserving inference and proposing symbolic masking techniques for sensitive edge-to-cloud transmissions. While these methods demonstrate the value of adaptive routing and planning, none of them address the specific problem of function calling, where the system must not only route queries but also predict, structure, and execute tool sequences under resource constraints.

Table~\ref{tab:related_comparison} summarizes the discussed approaches along five dimensions relevant to edge-first function calling. Notably, no prior work combines edge-cloud collaboration with function calling support, and adaptive routing in a closed-loop feedback system. ToolAssist is the first framework to unify all five properties, addressing a clear gap in the literature.

\begin{table}[t]
\centering
\caption{Comparison of related works across key dimensions.}
\label{tab:related_comparison}
\resizebox{\columnwidth}{!}{%
\begin{tabular}{l|c|c|c|c|c}
\toprule
\textbf{Method} & \makecell{\textbf{Edge-Cloud}\\\textbf{Collab.}} & \makecell{\textbf{Function}\\\textbf{Calling}} & \makecell{\textbf{Adaptive}\\\textbf{Routing}} & \makecell{\textbf{Tool Seq.}\\\textbf{Prediction}} & \makecell{\textbf{Edge-}\\\textbf{First}} \\
\midrule
Eco-LLM~\cite{patidar2025orchestration}          & \cmark & \xmark & \xmark & \xmark & \xmark \\
VELO~\cite{yao2025enhancing}                      & \cmark & \xmark & \xmark & \xmark & \xmark \\
CE-CoLLM~\cite{jin2024collm}                      & \cmark & \xmark & \xmark & \xmark & \cmark \\
Minions~\cite{narayan2025minions}                  & \cmark & \xmark & \xmark &  \xmark & \xmark \\
Less is More~\cite{paramanayakam2025less}  & \xmark & \cmark & \xmark & \xmark & \cmark \\
ToolGen~\cite{wang2024toolgen}                     & \xmark & \cmark & \xmark & \cmark & \xmark \\
HybridLLM~\cite{ding2024hybrid}                   & \cmark & \xmark & \cmark & \xmark & \cmark \\
SlimPLM~\cite{tan2024slimproxy}                   & \cmark & \xmark & \cmark & \xmark & \cmark \\
CoGenesis~\cite{zhang2024cogenesis}               & \cmark & \xmark & \xmark & \xmark & \cmark \\
EcoAgent~\cite{yi2026ecoagent}                     & \cmark & \xmark & \cmark & \xmark & \xmark \\
\midrule
\textbf{ToolAssist (Ours)}                        & \cmark & \cmark & \cmark & \cmark & \cmark \\
\bottomrule
\end{tabular}}
\end{table}

While some of these approaches provide fine-tuning-free function retrieval, they tend to perform poorly when the utilized LLM is limited in capability. To have an LLM-independent tool retriever that remains reliable regardless of the edge LLM's ability, using trained tool retrievers can be a reasonable choice. However, with the various options available in cloud collaborations such as routing~\cite{hu2024routerbench}, speculative decoding~\cite{oh2025uncertainty}, and cache reuse~\cite{singh2024llm}, leveraging a cloud LLM to suggest tool sequences for an edge LLM remains unexplored in the domain of function calling. In this work, we address this gap by proposing a collaborative framework that combines the planning capabilities of cloud LLMs with the efficiency of edge LLMs for function calling tasks.
\begin{figure*}[!t]
    \centering
    \resizebox{1.0\textwidth}{!}{
    \includegraphics[page=1, width=\linewidth, clip]{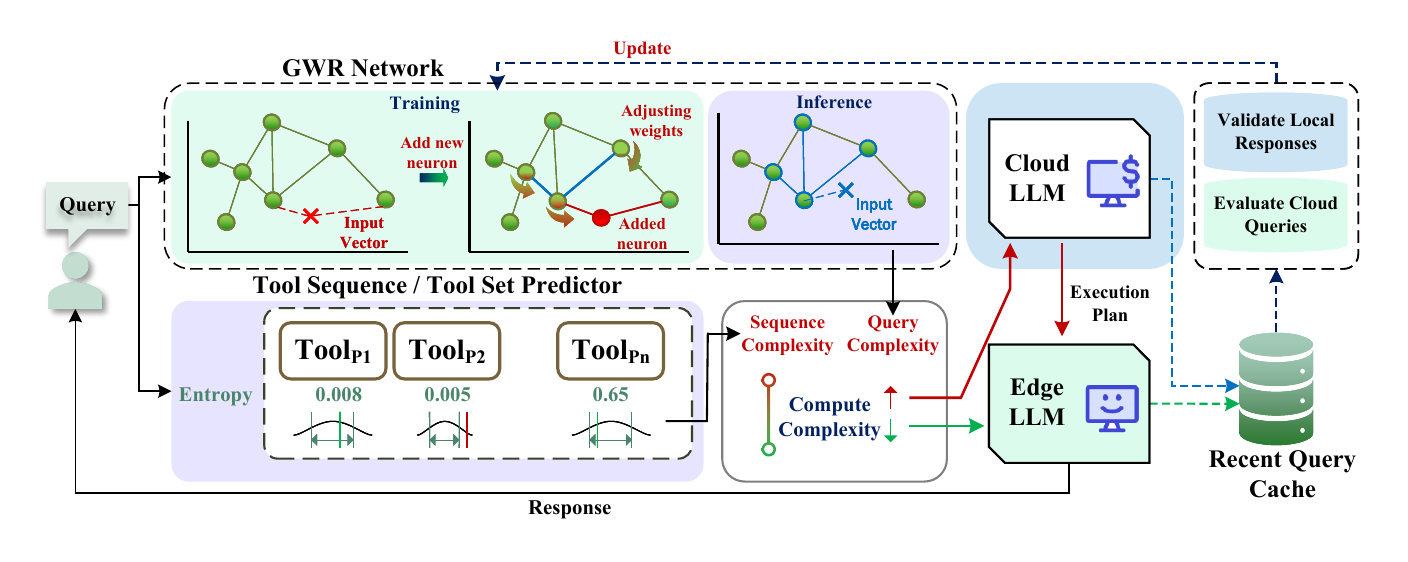}
    }
    \caption{\textbf{ToolAssist} performs two key operations: \begin{inparaenum}[(i)]
        \protect\item Routes queries between Local and Cloud based on the tool sequence and the past knowledge, and
        \protect\item routinely updates the past knowledge based on the recent routing decisions.
    \end{inparaenum}The framework computes a complexity value using GWR and the predicted tool sequence, and determines a \textit{Local Only} or a \textit{Cloud Assisted} execution.}
    \label{fig:method:overview}
\end{figure*}

\section{Methodology}\label{sec:methodology}
ToolAssist is designed as an \emph{adaptive runtime} for function calling on resource-constrained edge devices. For each input query, the system constructs a structured execution specification in the form of an ordered tool sequence with a minimal supporting tool set, and evaluates whether this specification can be reliably executed on the edge or requires cloud assistance. Crucially, this decision is not static; it is continuously refined based on both predicted execution characteristics and feedback from prior executions.

Unlike prior approaches that treat tool usage as either a retrieval or routing problem~\cite{patil2024gorilla,paramanayakam2025less}, ToolAssist formulates function calling as a \emph{closed-loop execution process}. The system not only predicts how a task should be executed, but also learns over time whether such execution decisions succeed on the edge. This allows ToolAssist to reduce ambiguity for the edge model while avoiding unnecessary cloud invocations, balancing latency, cost, and reliability under resource constraints.

As illustrated in Figure~\ref{fig:method:overview}, ToolAssist operates through three tightly coupled components that interact in a feedback loop:
\begin{inparaenum}[(a)]
    \item a \textbf{Tool Sequence/Set Predictor}, which generates a structured execution plan,
    \item a \textbf{Query Performance Predictor}, which estimates whether this plan can be successfully executed on the edge, and
    \item a \textbf{Query Performance Tracker}, which continuously updates these estimates using lightweight feedback from recent executions.
\end{inparaenum}
Rather than operating as independent stages, these components form a closed runtime loop in which execution outcomes refine future decisions, allowing ToolAssist to adapt to query complexity, tool interactions, and model behavior.

\subsection{Tool Sequence/Set Predictor}

A central challenge in edge-based function calling is not only identifying relevant tools, but constructing a \emph{valid execution structure} that captures dependencies across multiple steps. Small edge LLMs often fail in this stage; even when the correct tools are available, they struggle to organize them into a consistent sequence, leading to intermediate cascading failures~\cite{dang2025improving}. This limitation is fundamental in resource-constrained settings, where the model cannot rely on extensive reasoning or large context windows to recover from errors.

ToolAssist addresses this limitation by explicitly generating an \emph{execution plan} that encodes both ordering and dependency information. This plan consists of (i) an ordered tool sequence and (ii) a compact supporting tool set that acts as a fallback under uncertainty. By externalizing execution structure, ToolAssist reduces the reasoning complexity required from the edge LLM and enables controlled, step-by-step execution.

A key design requirement is to construct this execution plan efficiently while maintaining robustness across diverse and evolving queries. To achieve this, ToolAssist employs a \emph{hybrid prediction mechanism} integrated into the runtime. The system first generates a candidate sequence locally using a lightweight predictor, and then evaluates its reliability using a sequence-level uncertainty metric. Only when the predicted structure is deemed unreliable does the runtime invoke a cloud model to refine the plan. This makes cloud usage \emph{conditional and minimal}, rather than a default supervisory mechanism.

Importantly, this component is not a standalone predictor but part of the runtime decision loop. The predicted sequence, its uncertainty, and subsequent execution outcomes directly influence future decisions, enabling the system to adapt without requiring continuous retraining. This avoids the limitations of purely local or purely cloud-based approaches and ensures robustness under changing query distributions and toolsets.

\subsection{Local tool sequence prediction}

The local sequence predictor is implemented using a compact encoder--decoder transformer (T5-small), selected for its efficiency on edge hardware and its ability to model conditional sequences. Given an input query, the model generates an ordered list of tool invocations, where each step implicitly captures dependencies on prior outputs. The sequence is represented in a linearized form (e.g., \texttt{load\_images} $\rightarrow$ \texttt{filter\_by\_date\_range} $\rightarrow$ \texttt{add\_scatter\_plot} $\rightarrow$ \texttt{zoom\_map}), allowing sequence generation without requiring explicit structural annotations.

Training is performed on query--sequence pairs derived from prior executions. However, unlike traditional approaches that rely on extensive retraining, ToolAssist uses this model as an initial approximation of execution structure. Its predictions are always validated at runtime through uncertainty estimation and feedback from observed outcomes, reducing sensitivity to distribution shifts and unseen queries.

\subsection{Entropy-based uncertainty estimation}

To determine the reliability of the predicted sequence, ToolAssist introduces a \emph{sequence-aware uncertainty metric} based on token-level entropy. At each decoding step, the model produces a probability distribution over candidate tokens, and the entropy of the $n^{th}$ token is defined as:
\begin{equation}\label{eq:entropy}
    H(X) = -\sum_{i=1}^{n} P(x_i) \log P(x_i)
\end{equation}

Directly aggregating entropy across tokens is insufficient, as longer sequences naturally accumulate higher entropy. To address this, ToolAssist computes entropy at the \emph{tool level} rather than the token level. For a tool $Tool_q$ generated by tokens $\{x_k, \dots, x_{k+m}\}$, its entropy is defined as:
\begin{equation}
    H(Tool_q) = -\sum_{j=k}^{k+m} P(x_j) \log P(x_j)
\end{equation}
The predictor uses the embedding model's tokenizer; each tool therefore spans a variable number of tokens $m$, separated by a delimiter.
We then construct empirical entropy distributions for each tool using successful executions, capturing both the mean ($Tool_q^{\mu}$) and variance ($Tool_q^{std}$) of expected entropy values. At runtime, each predicted tool is evaluated against its learned distribution, and classified as reliable or unreliable based on its deviation from the expected range ($Tool_q^{\mu} \pm k \cdot Tool_q^{std}$).

Finally, sequence-level uncertainty is defined as the normalized contribution of unreliable tools:
\begin{equation}
Sequence_{uncertainty} = \frac{\sum_{i \in U} H(Tool_i)}{\sum_{i=1}^{N} H(Tool_i)}
\end{equation}
where $U$ denotes the set of unreliable tools and $N$ is the total number of predicted tools.

This formulation captures structural uncertainty at the level of tool dependencies, rather than individual tokens, enabling more accurate detection of invalid execution sequences. It also provides a principled signal for runtime decisions, including cloud escalation and execution control.

To further improve robustness, ToolAssist augments the predicted sequence with an \textbf{unordered support tool set} generated by a multi-label classifier. This auxiliary set acts as a bounded fallback space during execution, ensuring that:
\begin{inparaenum}[(i)]
    \item missing but relevant tools can be recovered,
    \item execution can tolerate partial sequence errors, and
    \item the candidate tool space remains limited to avoid overwhelming the edge model.
\end{inparaenum}

Unlike threshold-based retrieval, this support set is constructed via ranking, making it more robust to unseen or out-of-distribution queries. Together, the ordered sequence and support set form a resilient execution plan that balances structure and flexibility.

\subsection{Query Performance Predictor}\label{subsec:QPP}

Although the Tool Sequence/Set Predictor provides a candidate execution specification and uncertainty estimate, these alone do not determine edge execution success: small structural errors can cause failure, while the edge model may recover from imperfect sequences depending on the query context. As a result, sequence uncertainty alone is a poor indicator of execution success.

To address this, ToolAssist introduces a \textbf{Query Performance Predictor (QPP)}, which models the \emph{execution robustness} of the edge LLM. Instead of predicting correctness of the sequence itself, QPP estimates the likelihood that the edge model can successfully execute a \emph{possibly imperfect} execution specification. This shifts the problem from sequence accuracy to task-level execution success, which is the primary factor for edge reliability.

\begin{figure*}[!t]
    \centering
    \resizebox{0.92\textwidth}{!}{
    \includegraphics[page=1, width=\linewidth, clip]{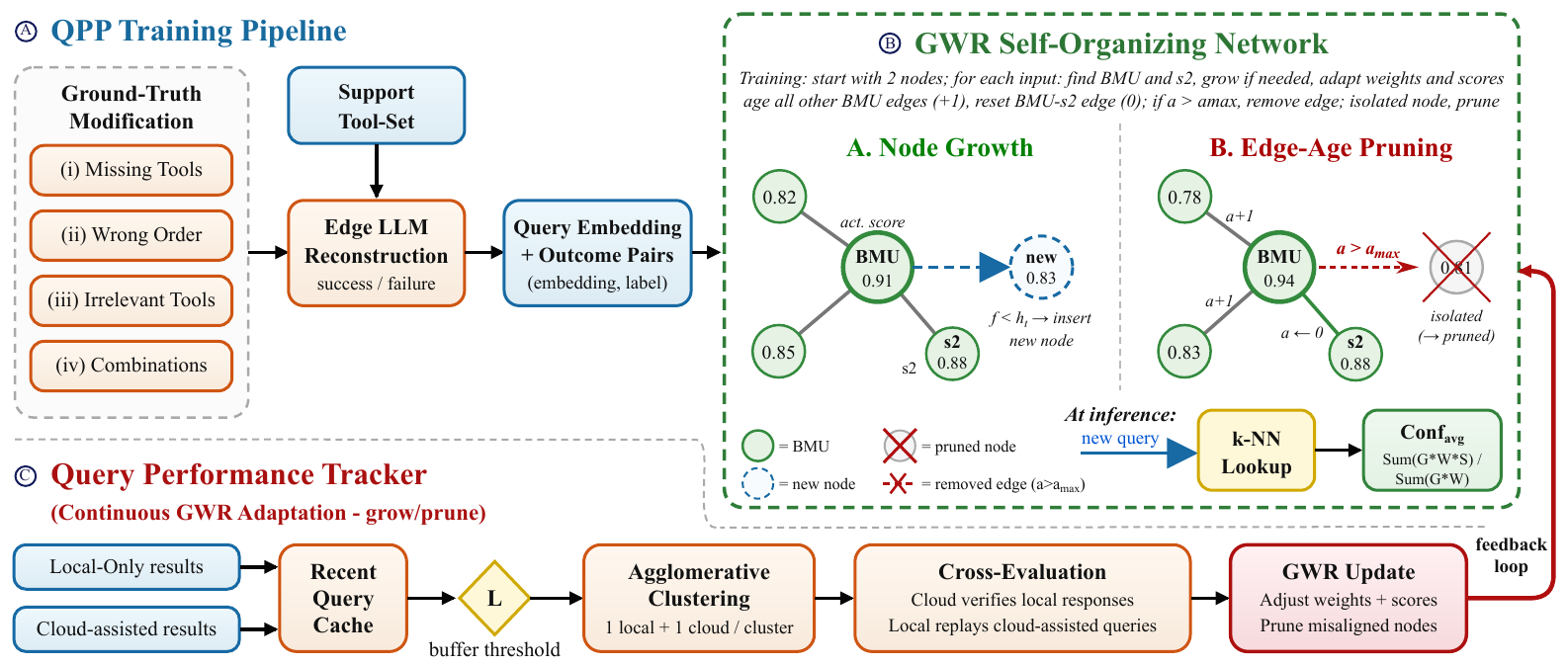}
    }
    \caption{The GWR-based Query Performance Predictor training and iterative refinement process. (A): Data generation process for the QPP training; (B): GWR growth and pruning mechanism; (c) Continuous adaptation flow of Query Performance Tracker.}
    \label{fig:gwr-illustration}
\end{figure*}

\paragraph{Pre-evaluation via controlled perturbations}
To characterize this capability, we construct a pre-evaluation process based on \emph{intentionally perturbed tool sequences}~\cite{xiong2025butterfly}. Starting from ground-truth sequences, we introduce controlled modifications that reflect common failure modes (Figure~\ref{fig:gwr-illustration} top):
\begin{inparaenum}[(i)]
\item \emph{Missing tools}, where required steps are removed,
\item \emph{Incorrect ordering}, where dependencies are violated, and
\item \emph{Irrelevant tools}, where extraneous steps are inserted.
\end{inparaenum}

These perturbations approximate the types of errors produced by lightweight predictors at runtime. For each modified sequence, the edge LLM attempts execution using the predicted sequence and its support tool set, and the outcome (success or failure) is recorded. This produces labeled observations that directly capture the model's ability to tolerate structural imperfections. Importantly, this pre-evaluation is performed offline and only once to initialize the competence model. It does not require continuous cloud supervision during deployment, and its role is limited to providing an initial approximation that is later refined through runtime feedback.

\paragraph{Topology-aware competence modeling}
A key challenge is generalizing these observations to unseen queries. Simple averages or static classifiers~\cite{moslem2026dynamic} fail to capture the variability of execution behavior across different query types. To address this, we employ a \textbf{Grow-When-Required (GWR)} network, which incrementally organizes queries into a topology that reflects both semantic similarity and empirical execution outcomes.

\begin{algorithm}[!t]

\caption{The adapted GWR Neural Network Training}
\label{alg:gwr}
\begin{algorithmic}[1]
\STATE \textbf{Initialize:} nodes $A \leftarrow \{n_1, n_2\}$, edges $C \leftarrow \emptyset$
\FOR{each query embedding $\xi$ with success label $S_{\xi}$}
    \STATE Find best match $s$ and second-best $t$
    \STATE Create or refresh edge $(s, t)$
    \STATE Compute activity $a = \exp(-\|\xi - w_s\|)$
    \IF{$a < a_T$ \AND $h_s < h_T$}
        \STATE \textit{// Grow new node}
        \STATE Create node $r$ with $w_r = (w_s + \xi)/2$
        \STATE Add edges $(r,s)$, $(r,t)$; remove $(s,t)$
        \STATE Initialize success score $p_r \leftarrow S_{\xi}$
    \ELSE
        \STATE \textit{// Adapt existing nodes}
        \STATE Update $w_s$ and neighbor weights toward $\xi$
        \STATE Update success score: $p_s \leftarrow \frac{p_s \cdot f_s + S_\xi}{f_s + 1}$
        \STATE Increment firing counters $f_s$, $f_i$
    \ENDIF
    \STATE Age edges from $s$; update habituation $h_s$, $h_i$
    \STATE Remove edges with age $> a_{\max}$ and isolated nodes
\ENDFOR
\end{algorithmic}
\end{algorithm}

The GWR network dynamically grows based on incoming query embeddings (Algorithm~\ref{alg:gwr}). For each input query embedding $\xi$, it identifies the closest matching nodes and updates their representations and associated \emph{success statistics} using the success label $S_\xi$. When a query is sufficiently different from existing nodes, a new node is created with the average of the input and best match weights as the new node's weight, enabling the model to represent previously unseen query types. Each node thus captures a local region of the query space along with an empirical estimate of execution success. Compared to fixed models, GWR enables 
\begin{inparaenum}[(i)]
    \item incremental updates without retraining,
    \item localized competence estimation, and 
    \item robustness to distribution shifts and evolving workloads.
\end{inparaenum}
The network behavior is governed by three hyperparameters: the activity threshold $a_T$, which controls the minimum novelty required to trigger node creation; the habituation threshold $h_T$, which prevents frequently activated nodes from spawning redundant neighbors; and the maximum edge age $a_{\max}$, which determines how long inactive connections persist before pruning. These values are determined through a grid search over the pre-evaluation dataset (Section~\ref{subsec:QPP}), selecting the combination that maximizes separation between successful and failed query regions in the learned topology. In our experiments, the confidence estimation uses $k=5$ nearest neighbors for the lookup described below.

\paragraph{Confidence estimation}
At inference time, the competence of the edge model for a query $Q$ is estimated using a $k$-nearest neighbor lookup over the GWR topology. The final confidence score is computed as:
\begin{equation}
    Conf_{avg}^{Q} = \frac{\sum_{i\in K} {(G_{Sim}^{i} \cdot W_{Evid}^{i})} \cdot G_{Success}^{i}} {\sum_{i \in K} (G_{Sim}^{i} \cdot W_{Evid}^{i})}
\end{equation}
where $G_{Sim}^{i}$ denotes the similarity between the query embedding and node $i$, $G_{Success}^{i}$ is the empirical success rate of that node, and $W_{Evid}^{i}$ represents the \emph{evidence weight}, defined as the number of past observations associated with node $i$. This weighting prioritizes nodes with more reliable statistics and reduces variance in sparse regions. This process produces a \emph{query-specific execution competence estimate} that reflects both semantic similarity and historical execution behavior, enabling robust generalization beyond previously seen queries.

\subsection{Execution mode selection}\label{subsec:execution}

At runtime, ToolAssist must determine whether a query can be reliably executed on the edge or requires cloud assistance. This decision is non-trivial, as failures can arise from two fundamentally different sources:
\begin{inparaenum}[(i)]
    \item \emph{structural uncertainty}, where the predicted tool sequence may be incomplete or incorrectly ordered, and
    \item \emph{execution limitations}, where the edge LLM may fail to execute even a structurally valid sequence.
\end{inparaenum}

Relying on either signal alone leads to suboptimal decisions. Low sequence uncertainty does not guarantee successful execution, while high execution competence does not compensate for severely flawed task structure. Therefore, ToolAssist combines both signals to form a unified measure of execution feasibility.

To achieve this, we define the \textbf{Local Competence Index (LCI)}:
\begin{equation}
    LCI(Q) = \alpha \cdot Conf_{avg}^{Q} + (1-\alpha)\cdot (1-Sequence_{uncertainty}^{Q})
\end{equation}
where $\alpha$ controls the relative importance of execution competence and structural confidence. 
The LCI captures the \emph{joint likelihood} that a query can be successfully executed on the edge, accounting for both the quality of the execution plan and the model’s ability to follow it. Based on this score, ToolAssist selects the execution mode:
\begin{equation}
Query_{mode} =
\begin{cases}
Local_{Only}, & \text{if } LCI(Q) \geq LCI^{thr} \\
Cloud_{Assisted}, & \text{otherwise}
\end{cases}
\end{equation}

The parameter $\alpha$ and threshold $LCI^{thr}$ work in complementary way. For a model with high reasoning capability, a higher $\alpha$ value will be more effective as the execution competence will be a more reliable signal, as the model can often recover from structural imperfections. Conversely, for a weaker model, a lower $\alpha$ will be more reasonable as the structural quality of the plan becomes more critical for successful execution. Considering this, our experiments utilized different $\alpha$ values in the range $[0.3, 0.7]$ for each model, which were optimized based on validation data. The threshold $LCI^{thr}$ on the other hand, controls the overall sensitivity of cloud escalation regardless of the relative weighting. This will make sure that the system does not become overly reliant on either signal, and can be tuned to achieve the desired balance between edge autonomy and cloud assistance. In our experiments, we set $LCI^{thr}=0.5$ for a fair comparison across models, although the framework does not depend on this specific choice.

Unlike static or heuristic routing policies, the decision process employed here is \emph{query-adaptive} and grounded in complementary signals that capture distinct failure modes. This enables ToolAssist to avoid unnecessary cloud escalations(i.e cloud assistance) when local execution is feasible, while preventing repeated failures on queries that exceed edge capability.

Cloud escalations are needed when the predicted sequence is structurally unreliable and the edge model is unlikely to successfully execute it even with access to the supporting tool set. For example, if the predicted sequence contains a minor ordering error but the edge model can still successfully execute the task using the available tools and supporting tool set, escalation is not necessary. In contrast, if the sequence misses a required tool or introduces a dependency-breaking error that makes successful execution by the edge model unlikely, cloud escalation becomes necessary. In ToolAssist, this corresponds to queries where $Sequence_{uncertainty}^{Q}$ is high and $Conf_{avg}^{Q}$ is low, yielding a low $LCI(Q)$. When this occurs, the cloud is invoked to refine the execution plan by returning a more reliable tool sequence and support set, while the edge model remains responsible for executing the refined plan. This allows ToolAssist to correct structurally difficult queries without offloading end-to-end execution, thereby minimizing cloud usage while improving the likelihood of successful completion.

Once the execution mode is determined, ToolAssist proceeds through one of two paths. In $Local_{Only}$ mode, the edge LLM receives the locally predicted tool sequence and support tool set, and executes the query independently without any cloud interaction. In $Cloud_{Assisted}$ mode, the query along with the available tool definitions is forwarded to the cloud LLM, which returns a refined tool sequence and support set. Crucially, the cloud does not execute the query itself. The cloud-generated plan replaces the locally predicted one, and the edge LLM carries out execution using the refined structure. This bounds the information exchanged with the cloud to the query and tool definitions alone, avoiding the need to transmit intermediate execution states or tool outputs. As a result, the cloud interaction remains lightweight compared to approaches that maintain persistent cloud-edge execution sessions or rely on the cloud for step-by-step verification.

Importantly, the effectiveness of this decision improves over time as the competence estimates are continuously refined by the Query Performance Tracker, allowing the system to adapt to evolving workloads and model behavior.
\subsection{Query Performance Tracker}

The Query Performance Predictor (Section~\ref{subsec:QPP}) provides an initial estimate of the edge model’s execution competence based on pre-evaluated data. However, a static estimate is insufficient for real-world deployment. In practice, both the \emph{query distribution} and the \emph{behavior of the edge LLM} evolve over time, leading to shifts that cannot be captured by offline evaluation alone. 

To address this, ToolAssist introduces the \textbf{Query Performance Tracker}, a \emph{closed-loop adaptation mechanism} that continuously refines competence estimates using live execution feedback. Unlike prior approaches that rely on periodic retraining or cloud supervision, the tracker operates as an integral part of the runtime, enabling \emph{online calibration of execution reliability} under resource constraints.

\paragraph{Feedback collection}
At runtime, feedback is collected from two complementary sources:
\begin{inparaenum}[(i)]
    \item \textbf{Local executions}, which provide direct evidence of success or failure under the current edge configuration, and
    \item \textbf{Cloud-assisted executions}, which indicate queries that were predicted to be difficult or uncertain for the edge.
\end{inparaenum}

Rather than storing all observations indiscriminately, ToolAssist maintains a bounded buffer of recent query--outcome pairs, prioritizing \emph{informative samples}. Specifically, local executions are always retained, as they reflect actual edge behavior, while cloud-routed queries are selectively stored only when they correspond to \emph{novel or weakly represented regions} of the GWR topology. This design prevents redundancy while preserving coverage of the evolving query space.

\paragraph{Cross-evaluation for reliability refinement}
A key challenge is that execution outcomes alone may be noisy or incomplete (e.g., silent failures or partially correct sequences). To address this, the tracker performs a lightweight \emph{cross-evaluation} step that reconciles local and cloud behavior. When sufficient samples are collected (buffer size $L$), queries are grouped by semantic similarity, and representative samples are selected for refinement.

For queries originally executed in $Cloud_{Assisted}$ mode, the tracker replays them on the edge LLM to assess whether the local model can now successfully construct the sequence. Conversely, for queries executed locally, the cloud model is used as a \emph{verification model} to validate the local sequence prediction and detect potential false positives. This bidirectional validation produces higher-fidelity query--success labels that more accurately reflect true tool selection capability of the local model. In both cases, the cloud model's responses are treated as higher-fidelity references because the cloud model is selected to be more powerful and accurate than the edge model. Importantly, the cloud model is employed only for tool sequence prediction or validation, and not for end-to-end execution.

The refined observations are used to incrementally update the GWR network. Node weights, success statistics, and neighborhood structures are adjusted to reflect recent behavior, while outdated or inconsistent nodes are pruned. Importantly, this update process is \emph{localized} and does not require retraining the entire model, preserving efficiency and enabling continuous adaptation.
The Query Performance Tracker thus maintains competence estimates under evolving workloads and toolsets, making ToolAssist a \emph{self-adaptive runtime}.

It is important to note that the cloud model serves as a sequence-level reference, not an absolute oracle. Cross-evaluation therefore measures alignment between local and cloud sequence predictions rather than absolute correctness. Given the cloud model's higher relative capability, this alignment provides a practical proxy for local reliability without manual labeling or extensive retraining.

By tightly integrating feedback collection, cross-validation, and topology adaptation, the tracker ensures that routing decisions remain both \emph{data-driven and robust}, reducing unnecessary cloud invocations while avoiding repeated local failures. This closed-loop design is a key differentiator from static routing or orchestration pipelines, enabling ToolAssist to operate reliably in dynamic edge environments.

\section{Experimental Results}\label{sec:experimental}

\subsection{Benchmarks and  Deployment Setup}

To demonstrate our framework's effectiveness, we perform a comprehensive evaluation using two benchmarks:
\begin{inparaenum}[(i)]
\item Berkeley Function Calling Leaderboard (BFCL-v2)~\cite{patilberkeley}, and
\item GeoEngine~\cite{singh2024geollm}.
\end{inparaenum}
These benchmarks are selected to evaluate the two execution regimes discussed in Section~\ref{sec:intro}: (i) single or multiple independent tool calls, and (ii) multi-step tool sequences in which tools are executed as a dependency chain, with the output of one tool serving as the input to the next.  
The benchmarks also contain moderately sized, domain-focused tool pools, which align with practical edge-first deployments where the available tools are typically constrained to a limited application domain~\cite{li2024agent,antonopoulos2025agile}. Therefore, our evaluation focuses on whether ToolAssist can improve execution reliability and reduce cloud reliance under realistic edge deployment conditions, rather than on cloud-scale retrieval over hundreds of heterogeneous tools. We discuss the implications of scaling to larger tool pools in Section~\ref{sec:discussion}.
BFCL-v2 includes both \emph{single} and \emph{parallel} function-calling tasks, where multiple tools may be invoked independently. This setting primarily stresses \emph{tool selection under ambiguity}, as the model must identify the correct subset of tools without strict ordering constraints. In contrast, GeoEngine consists of \emph{multi-step, dependency-driven queries}, where tools must be executed in a specific order. Errors in sequencing directly lead to failed or partially completed tasks. This benchmark therefore evaluates the ability to \emph{construct and execute structured tool sequences}. 

All experiments are conducted on an NVIDIA Jetson AGX Orin platform, featuring:
\begin{inparaenum}[(\bgroup\bfseries i\egroup)]
    \item 2048-core NVIDIA Ampere GPU with 64 Tensor Cores,
    \item 12-core ARM Cortex-A78 CPU, and
    \item 64GB LPDDR5 memory.
\end{inparaenum}
With a peak performance of 270 TOPS, this platform represents a realistic \emph{edge deployment environment} for small LLMs. 

\subsection{Compared Methods}

We evaluate three variants of ToolAssist to isolate the contribution of each component:
\begin{inparaenum}
    \item $ToolAssist_{Local}$: Executes locally using predicted tool sequences without runtime adaptation.
    \item $ToolAssist_{NCT}$: Incorporates the Query Performance Predictor with a fixed (offline-trained) competence model.
    \item $ToolAssist_{CT}$: Enables continuous updates through the Query Performance Tracker, forming a \emph{closed-loop adaptive runtime}.
\end{inparaenum}
The distinction between $NCT$ and $CT$ is critical. While both use identical models, $CT$ continuously refines its execution decisions based on observed outcomes. This allows us to directly evaluate the benefit of \emph{online adaptation}, addressing the limitations of static inference-time optimization.

We compare these variants against three other approaches:
\begin{inparaenum}
\item $Baseline$: The edge LLM is given the full tool set without any structure or filtering.
\item $Minion_S$~\cite{narayan2025minions}: A hybrid approach where tool sequencing is always offloaded to the cloud and the remaining steps, including tool execution, are handled locally.
\item $LiS$~\cite{paramanayakam2025less}: An edge-only method that relies on the LLM's internal reasoning for tool composition.
\end{inparaenum}

\begin{figure*}
     \centering
        \resizebox{1.0\textwidth}{!}{\includegraphics[page=1, trim=0cm 0.5cm 0cm 0.6cm, width=\linewidth, clip]{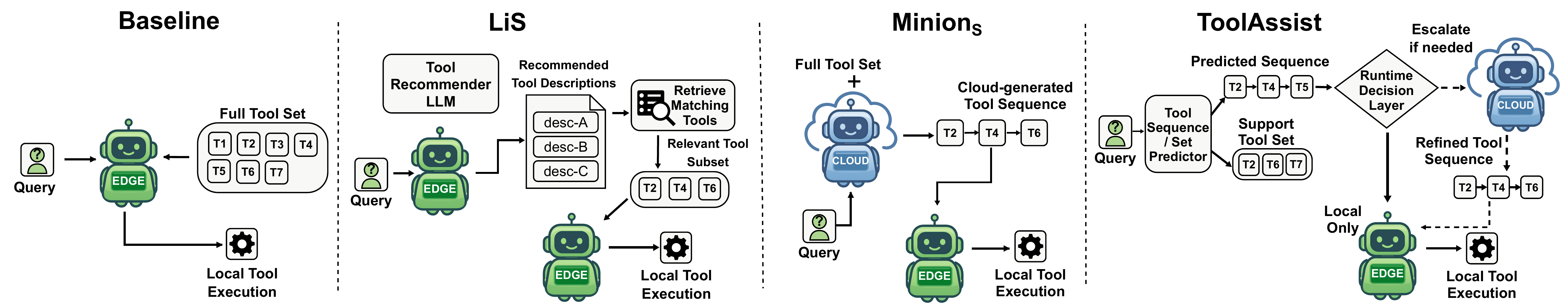}}
        \caption{Edge, Cloud LLM usage patterns across compared baselines.}
        \label{fig:eval:usage_patterns}
\end{figure*}

Originally, $Minion_S$ was designed as an edge-cloud collaboration method for RAG tasks over large documents, where the cloud LLM creates an execution plan that is then carried out locally. We adapt this idea to an equivalent function-calling setting by treating tool sequence prediction as the cloud-generated plan, while keeping the remaining execution steps on the edge. Thus, $Minion_S$ serves as a hybrid cloud-edge baseline in which cloud assistance is always used for planning. $LiS$, on the other hand, is a function-calling method that first uses the edge LLM as a \emph{tool recommender} to propose ideal tool descriptions that could solve the query. Based on these recommended descriptions, the method retrieves the most relevant tools from the actual tool pool and executes the task locally. In this way, $LiS$ significantly reduces the number of tools presented to the edge LLM and provides an unordered but relevant subset of tools. Although both $LiS$ and $Baseline$ are edge-only methods, $Baseline$ exposes the LLM to the full tool set, whereas $LiS$ substantially reduces tool-selection ambiguity by providing a smaller relevant subset. In contrast, ToolAssist predicts an explicit ordered tool sequence together with a supporting tool set, which guides execution and is particularly beneficial for multi-step tasks with dependencies. The Figure~\ref{fig:eval:usage_patterns} illustrates the different edge and cloud usage patterns across these baselines, highlighting how ToolAssist's runtime decision layer selectively engages cloud assistance based on predicted execution reliability.

The compared baselines therefore span three execution paradigms: \emph{unstructured edge execution}, \emph{edge-only retrieval-assisted execution}, and \emph{always cloud-assisted planning with local execution}. ToolAssist differs from these baselines by introducing a \emph{runtime decision layer} that selectively uses cloud assistance only when local execution is unlikely to be reliable.

\subsection{Model Selection}\label{subsec:model_selection}

To reflect realistic edge capabilities, we evaluate seven LLMs in the sub-5B parameter range:
\begin{inparaenum}[(i)]
    \item Granite3.1 (1B, 3B)~\cite{abdelaziz2024granite},
    \item Llama3.2 (1B, 3B)~\cite{grattafiori2024llama},
    \item Qwen3 (1.7B, 4B)~\cite{yang2025qwen3}, and
    \item SmolLM3 (3B)~\cite{bakouch2025smollm3}.
\end{inparaenum}
Evaluating across multiple architectures and model sizes ensures that improvements are not tied to a specific model. 
As the cloud model, we use GPT-4.1-mini. This model was selected based on observations across multiple cloud models, including GPT-4.1 and GPT-5. While their end-to-end performance varies with model capability, their relative performance as tool sequence predictors remains more consistent. This makes GPT-4.1-mini a practical choice for the cloud component, as it provides a good balance between performance and efficiency. To contextualize the selected cloud model's performance, we also include a \emph{Cloud-only} baseline that uses GPT-4.1-mini to perform the entire task end-to-end without any edge model involvement. This allows us to compare the gains relative to the employed cloud model. It is important to note that the \emph{Cloud-only} baseline is not an oracle, but rather a reference point for comparison with the cloud model used in the ToolAssist framework.

\subsection{Evaluation Metrics}

We report the following metrics:
\begin{inparaenum}
    \item[\circled{i}] \textbf{Success Rate (ScsRT):} Percentage of queries successfully completed with correct tool usage and final output.
    \item[\circled{ii}] \textbf{Correctness (CrCT):} Step-level accuracy, measuring whether intermediate tool invocations follow the correct sequence and arguments.
    \item[\circled{iii}] \textbf{Normalized Response Time ($N_T$):} Average execution time normalized to the Baseline for each model, enabling fair comparison across configurations.
\end{inparaenum}
These metrics jointly capture three dimensions: \emph{task completion}, \emph{execution fidelity}, and \emph{efficiency}. This is important because ToolAssist does not optimize a single objective, but balances correctness and performance under resource constraints.

\begin{figure}[t!]
    \centering
    \resizebox{1\columnwidth}{!}{\includegraphics[width=\linewidth, clip]{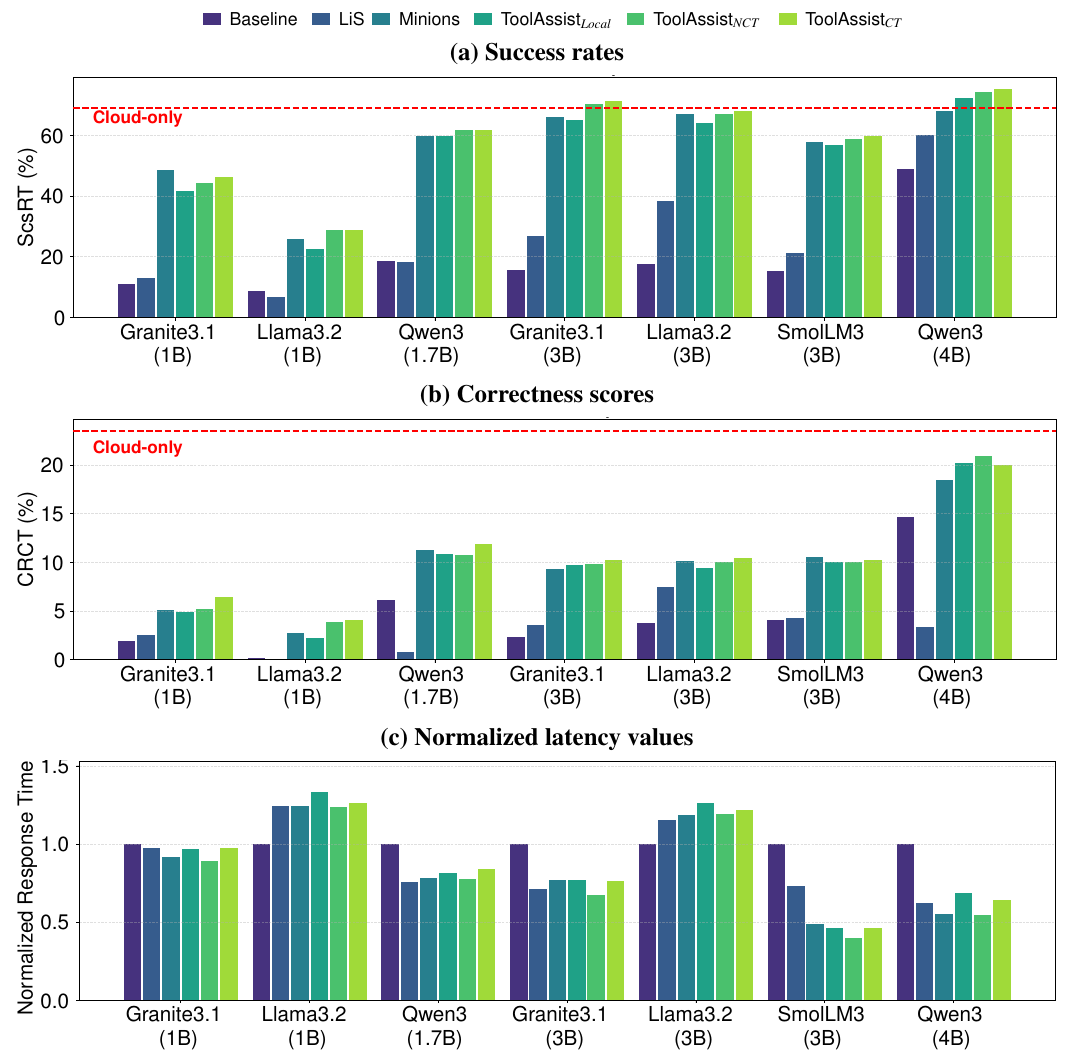}}
    \caption{Comparison of ToolAssist variants ($ToolAssist_{Local}$, $ToolAssist_{NCT}$, $ToolAssist_{CT}$) against Baseline, Minion$_S$, and LiS on the GeoEngine benchmark.}
    \label{fig:eval:geotool}
\end{figure}

\afterpage{
\begin{figure}[]
    \centering
    \resizebox{1\columnwidth}{!}{\includegraphics[width=\linewidth, clip]{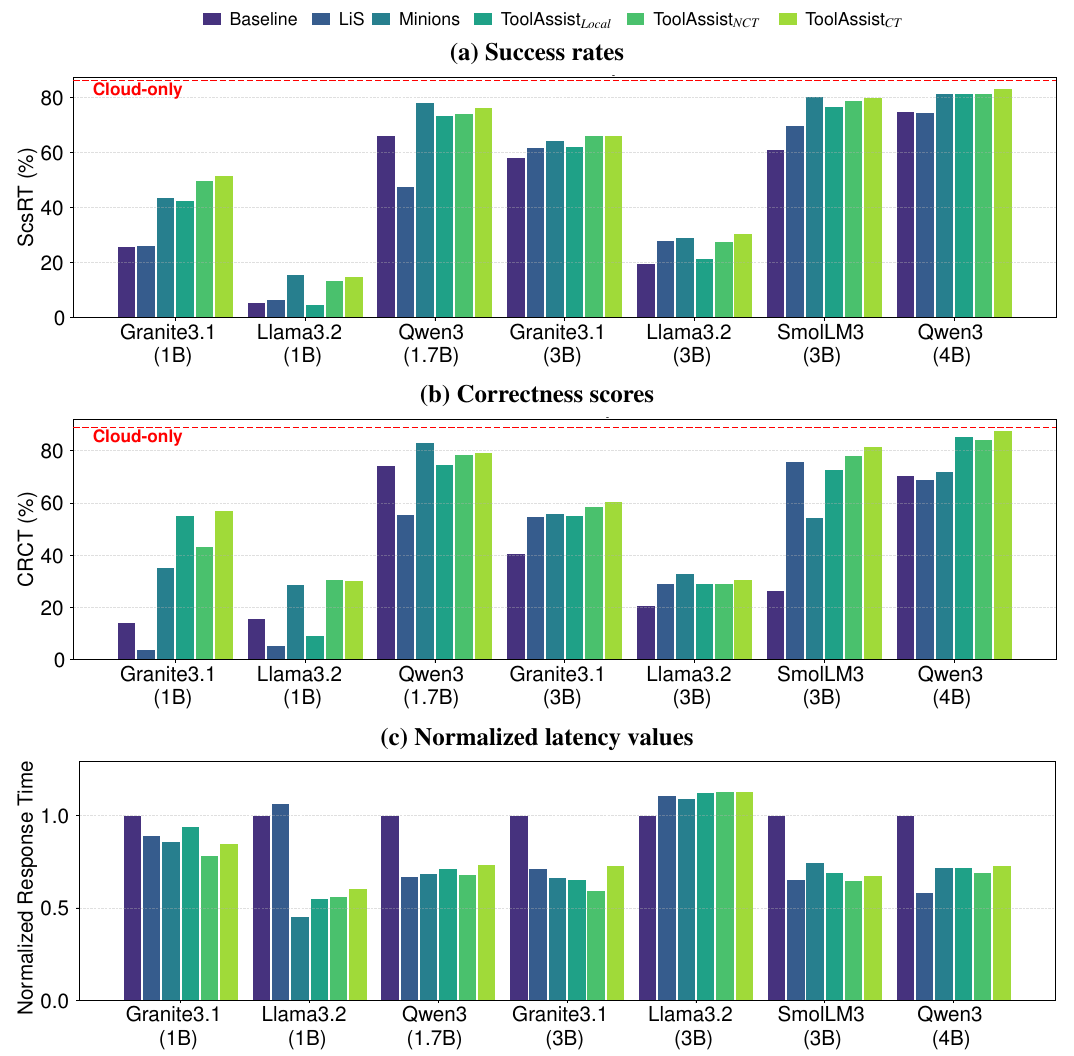}}
    \caption{Performance comparison of ToolAssist variants and baseline methods on the BFCL-v2 benchmark.}
    \label{fig:eval:gorilla}
\end{figure}
}

For tool sequence and set prediction, we employed T5-small transformer model, which has only 60.5M parameters and is significantly efficient than fine-tuning LLMs for native tool prediction, like in ToolGen (8B)~\cite{wang2024toolgen} and Gorilla (7B)~\cite{patil2024gorilla}. We took a small query subset from the benchmarks and applied chain-of-thought/few-shot-based augmentation using GPT-4.1 to generate synthetic training data. This augmentation covered all tools in the benchmarks by generating queries similar to the provided examples, and queries generated through the LLM's own reasoning.
The trained sequence predictor model showed 89.5\% and 73\% tool coverage for BFCL and GeoEngine respectively, and the tool-set predictor expanded the coverage by 3\% and 8.2\% respectively.

\subsection{Execution Performance Comparison}

Figure~\ref{fig:eval:geotool} presents the results on the GeoEngine benchmark, which evaluates multi-step, dependency-driven execution. Across all models, ToolAssist consistently achieves higher $ScsRT$ and $CrCT$ compared to both $Minion_S$ and $LiS$. In particular, ToolAssist reaches up to 75.26\% success rate and 20.95\% correctness, outperforming $LiS$ in all cases and $Minion_S$ in most configurations. A key observation is that $Minion_S$, despite relying on cloud-generated tool sequences for every query, does not consistently achieve the best performance. This highlights an important limitation of purely cloud-assisted approaches: accurate sequence generation alone is not sufficient if execution is not adapted to the capabilities of the edge model. ToolAssist addresses this by combining predicted sequences with an auxiliary tool set, enabling recovery when the predicted sequence is incomplete or partially incorrect.
Comparing the three variants, $ToolAssist_{CT}$ achieves consistent improvements over others, with average gains of 1.03\%, 4.04\%, and 2.52\% over $ToolAssist_{NCT}$, $ToolAssist_{Local}$, and $Minion_S$, respectively. These gains show that runtime feedback improves decisions over time under a fixed model and tool set. Importantly, $ToolAssist_{Local}$ performs close to cloud-assisted methods, indicating that structured tool sequence prediction alone significantly enhances edge LLMs.\\ 

In terms of efficiency, ToolAssist achieves lower latency than the Baseline, with average speedups of 1.32$\times$, 1.41$\times$, and 1.35$\times$ for $ToolAssist_{CT}$, $ToolAssist_{NCT}$, and $ToolAssist_{Local}$, respectively. Slightly higher execution times observed in some Llama models are explained by fewer early failures compared to naive baselines, which can terminate prematurely and thus appear faster. The small overhead of $ToolAssist_{CT}$ is due to the continuous update process, representing the cost of maintaining an adaptive runtime.

Figure~\ref{fig:eval:gorilla} shows the results on the BFCL benchmark, which focuses on single-step and parallel function calling. Similar trends are observed, with ToolAssist consistently outperforming all baselines. In this setting, $ToolAssist_{CT}$ achieves the highest performance, reaching 83\% success rate and 87.57\% correctness. The performance gap between ToolAssist and the baselines is \emph{more pronounced} in BFCL compared to GeoEngine, indicating that ToolAssist effectively reduces tool selection ambiguity even when strict execution ordering is not required. However, we observe that Llama3.1-3B exhibits lower performance compared to GeoEngine. This behavior is attributed to lower tool sequence prediction confidence on BFCL queries, which limits the model's ability to correct imperfect sequences during execution. Overall, ToolAssist$_{CT}$ improves success rate by 13.02\% over the Baseline and by 1.6\% over $Minion_S$. These results demonstrate that ToolAssist generalizes across different execution regimes, maintaining high performance in both structured (GeoEngine) and less constrained (BFCL) settings.

An important observation from the GeoEngine benchmark is that ToolAssist variants achieve higher success rates than the \emph{Cloud-only} baseline, by about 6\%, even though ToolAssist uses the same cloud model as a reference for tool sequence prediction. While this result may seem counterintuitive, it is important to note that the selected cloud model serves as a more reliable reference rather than an oracle. In the \emph{Cloud-only} baseline, the cloud model is responsible for the complete end-to-end function-calling workflow. In ToolAssist, however, the cloud model is used only when the runtime selects $Cloud_{Assisted}$ mode, where it provides a refined tool sequence and support tool set; otherwise, the edge model uses the locally predicted sequence and support set in $LocalOnly$ mode. In both cases, the final execution is performed by the edge model using ToolAssist's execution plan, which provides an explicit tool order and a bounded auxiliary tool space. This allows the edge model to benefit from the locally predicted execution structure when it is reliable, or from cloud-generated sequence-level guidance when local confidence is insufficient, rather than requiring a single model to infer and execute the complete tool workflow end-to-end. As a result, ToolAssist can successfully complete some additional GeoEngine queries that the evaluated \emph{Cloud-only} workflow fails to execute correctly. Thus, while the advantage observed on GeoEngine should not be interpreted as ToolAssist outperforming the best possible cloud-based execution, it shows that ToolAssist's structured execution-plan design can enable smaller edge models to exceed the performance of the evaluated, more capable cloud model under a standalone end-to-end execution workflow.

\begin{figure}[h]
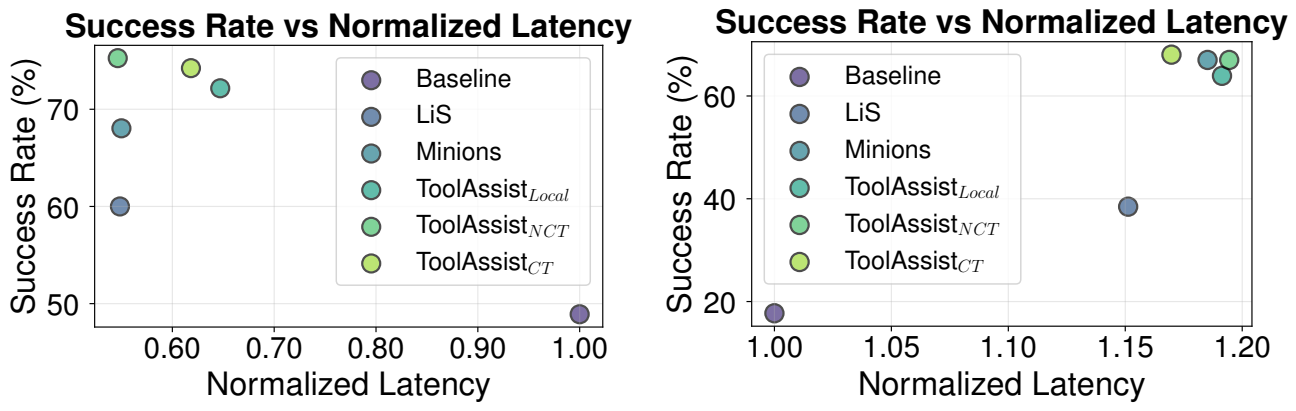

    \centering
    \begin{subfigure}{0.49\columnwidth}
        \centering
        \resizebox{\textwidth}{!}{\input{results/geotool/latency_vs_successrate_geotool_QW3-4B.pgf}}
        \caption{Qwen3-4B}
        \label{fig:qwen3-4b-SC-LA}
    \end{subfigure}%
    \begin{subfigure}{0.49\columnwidth}
        \centering  
         \resizebox{\textwidth}{!}{\input{results/geotool/latency_vs_successrate_geotool_LM3.2-3B.pgf}}
        \caption{Llama3.2-3B}
        \label{fig:Llama32-3b-SC-LA}
    \end{subfigure}%

    \caption{Success Rate vs Normalized latency comparison plots for Qwen3-4B model and Llama3.1-3B model. }
    \label{fig:sr_la_comp}
\end{figure}

Figure~\ref{fig:sr_la_comp} jointly visualizes success rate and normalized latency, where the ideal operating point lies in the upper-left region (high success, low latency). Comparing these two models reveals how model capability influences the benefit profile of ToolAssist.

For Qwen3-4B (Figure~\ref{fig:qwen3-4b-SC-LA}), all ToolAssist variants cluster in this desirable region, achieving both higher success rates and lower latency than every baseline. This indicates that for stronger models, structured execution guidance primarily serves as an efficiency mechanism: the model is already capable of executing most queries, and ToolAssist reduces redundant reasoning by providing explicit tool ordering, translating directly into latency savings. In contrast, Llama3.2-3B (Figure~\ref{fig:Llama32-3b-SC-LA}) shows a different pattern. Here, ToolAssist variants and competing methods all exhibit higher latency than the Baseline. This occurs because the Baseline fails early on most queries and terminates before completing execution, artificially lowering its response time. ToolAssist, by providing structured sequences that enable the model to progress further into execution, increases both the completion rate and the per-query compute time.

This contrast illustrates a broader trend across model families. For models with stronger instruction-following ability (Granite3.1-3B, Qwen3-4B, SmolLM3-3B, and notably Qwen3-1.7B despite being smaller), ToolAssist yields simultaneous gains in both success rate and efficiency, as these models can effectively leverage structured guidance without additional overhead. For models with weaker capability (Granite3.1-1B, Llama3.2-1B, and to a lesser extent Llama3.2-3B), the gains are concentrated in success rate rather than latency, as the additional execution depth enabled by ToolAssist comes at the cost of longer per-query processing. This suggests that ToolAssist's value proposition shifts with model capability: for stronger edge models it acts as an efficiency optimizer, while for weaker ones it functions as a capability amplifier that enables tasks that would otherwise fail entirely.

\subsection{Effect of Continuous Adaptation on Competence Estimation}

\begin{figure*}
     \centering
        \resizebox{1.0\textwidth}{!}{\input{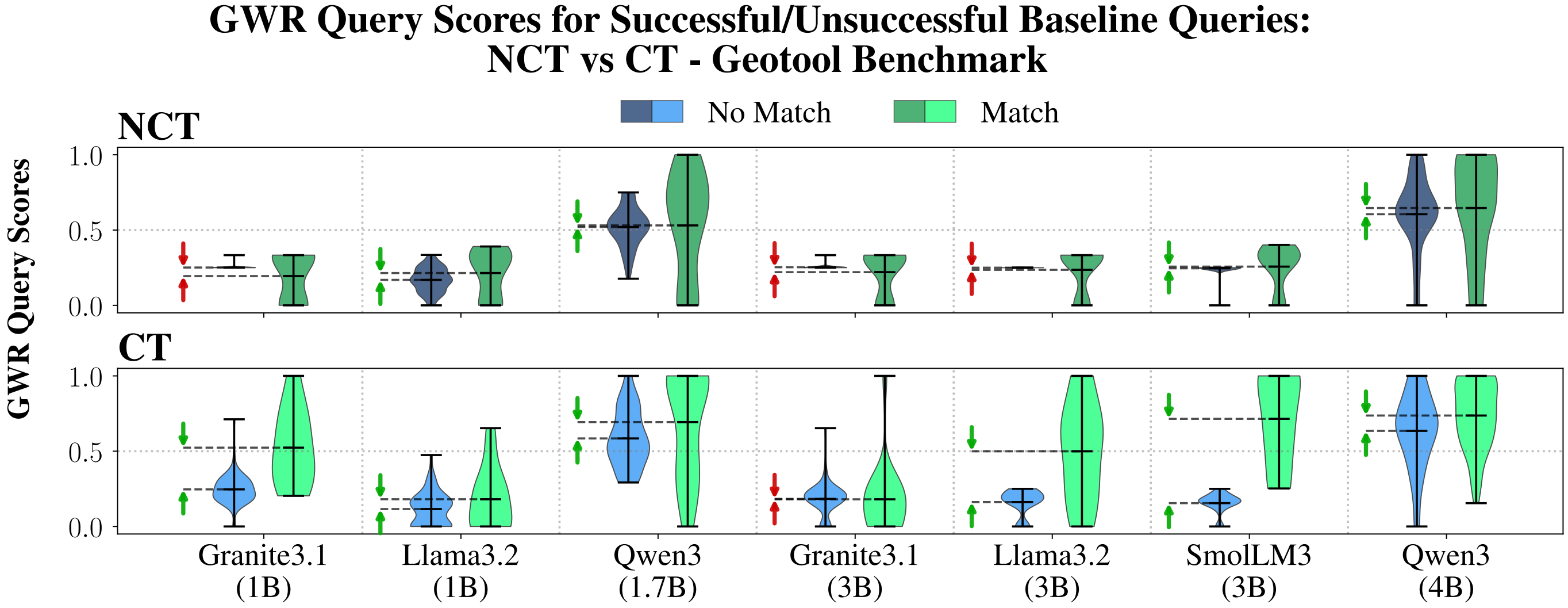}}
        \caption{Distribution of GWR competence scores under the $ToolAssist_{NCT}$ (top) and $ToolAssist_{CT}$ (bottom) configurations. \emph{Match} and \emph{No-Match} denote queries for which the Baseline execution selected the correct and incorrect tools, respectively.}
        \label{fig:gwr-scores}
\end{figure*}

Figure~\ref{fig:gwr-scores} shows the distribution of GWR-based competence scores for queries where the Baseline execution selected the correct tools (\emph{Match}) versus incorrect tools (\emph{No-Match}). The Baseline is used as the reference as it reflects the edge LLM's unassisted behavior, which is precisely what the competence model aims to predict. The top row corresponds to the $ToolAssist_{NCT}$ configuration (static), while the bottom row corresponds to $ToolAssist_{CT}$ (continuous updates).

The key observation is that continuous adaptation improves the separation between successful and failed executions. In $ToolAssist_{CT}$, queries that lead to correct tool selection (\emph{Match}) are consistently associated with higher competence scores, while failed queries (\emph{No-Match}) shift toward lower scores. This results in a clearer distinction between the two groups compared to $ToolAssist_{NCT}$.

Importantly, the gap between the mean scores of \emph{Match} and \emph{No-Match} increases across all evaluated LLMs under $ToolAssist_{CT}$. This indicates that the competence estimator becomes more discriminative over time, improving the system's ability to distinguish between queries that can be reliably executed locally and those that require assistance.

All experiments use a threshold of $LCI^{thr}=0.5$ for execution mode selection. Increasing this threshold makes the system more conservative (favoring cloud assistance), while decreasing it increases reliance on local execution. The improved separation achieved by $ToolAssist_{CT}$ makes this threshold more effective, as decisions are based on better-calibrated competence estimates.

Overall, the improved score separation under $ToolAssist_{CT}$ translates directly into better routing decisions. $ToolAssist_{CT}$ achieves the highest average performance across all LLMs, with an average improvement of 5.01\% over $ToolAssist_{Local}$, followed by $ToolAssist_{NCT}$. While $ToolAssist_{NCT}$ already improves over $ToolAssist_{Local}$ through its static competence model, $ToolAssist_{CT}$ further narrows the overlap between \emph{Match} and \emph{No-Match} distributions, producing better-calibrated competence estimates that lead to more accurate execution mode selection.

\subsection{Cost Efficiency and Cloud Usage}

Tables~\ref{tab:relative_cost_index_geoengine} and~\ref{tab:relative_cost_index_gorilla} report the cost impact of each method. This analysis focuses on approaches that involve cloud interaction:
\begin{inparaenum}
    \item $Minion_S$,
    \item $ToolAssist_{NCT}$, and
    \item $ToolAssist_{CT}$.
\end{inparaenum}

To enable a fair comparison, we define the \textbf{Relative Cost Index (RCI)} as the normalized monetary cost required to complete a fixed workload, where the cloud-only execution is set to a reference cost of $\$100$. Lower RCI values therefore indicate higher cost efficiency.

Table~\ref{tab:relative_cost_index_geoengine} presents the results for the GeoEngine benchmark. Since $Minion_S$ relies on the cloud for all queries, its RCI remains constant across all evaluated LLMs. In contrast, ToolAssist selectively invokes the cloud based on runtime decisions, resulting in significantly lower cost.
Across all configurations, both $ToolAssist_{NCT}$ and $ToolAssist_{CT}$ achieve substantial cost reductions compared to $Minion_S$. For example, using the Qwen3-4B model, which achieves the highest $ScsRT$ and $CrCT$, ToolAssist reduces cost by up to 9.4$\times$ relative to cloud-only execution. This demonstrates that high accuracy can be maintained while significantly limiting cloud usage.

We also observe that cost varies across models. For instance, Llama3.2 incurs higher cost due to more frequent cloud escalation, reflecting its lower standalone capability on these tasks. In contrast, models such as Qwen3-1.7B achieve competitive performance even under $ToolAssist_{Local}$, indicating that fewer queries require assistance.

\begin{figure}[t]
    \centering
    \resizebox{1.0\columnwidth}{!}{\input{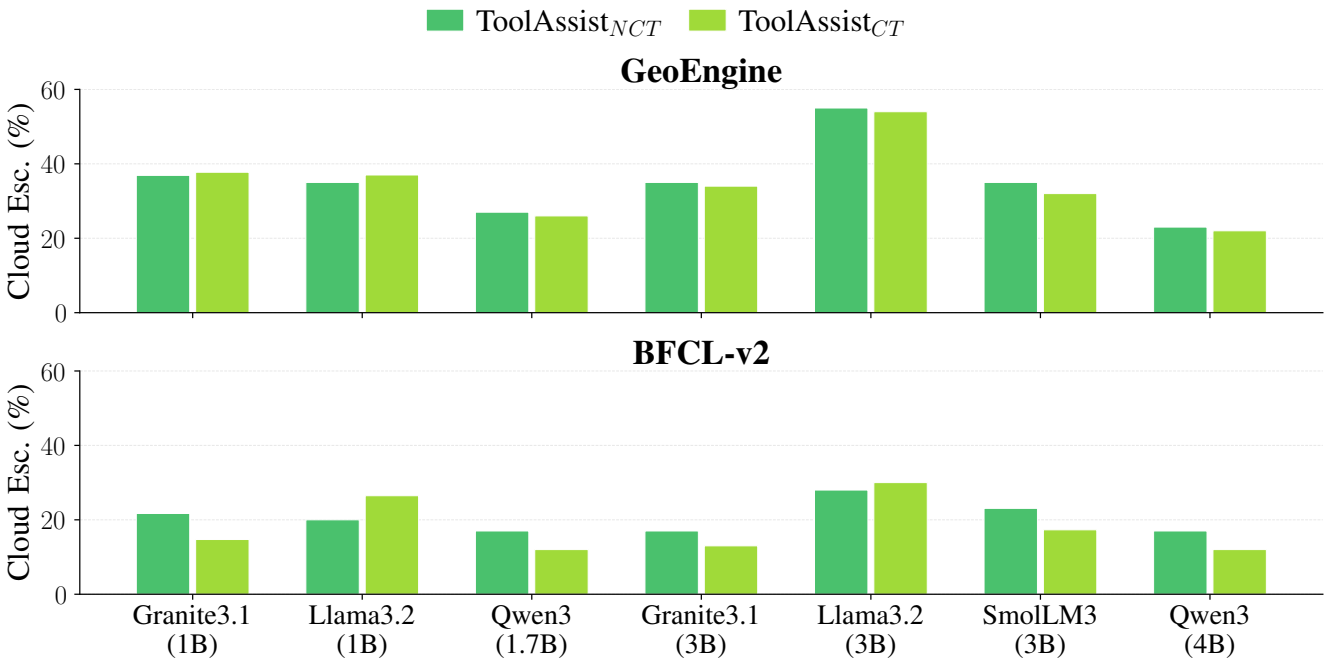}}
    \caption{Cloud escalation rate (\%) per model on GeoEngine. Lower values indicate greater reliance on local execution.}
    \label{fig:escalation_rate}
\end{figure}

To provide a more direct view of this behavior, Figure~\ref{fig:escalation_rate} reports the cloud escalation rate, defined as the fraction of queries routed to the cloud, for each model under $ToolAssist_{NCT}$ and $ToolAssist_{CT}$. While the RCI tables capture the monetary impact of cloud usage, the escalation rate reveals the underlying routing behavior that drives these costs. Models with stronger standalone capability (e.g., Qwen3-1.7B, Qwen3-4B, SmolLM3-3B) consistently exhibit lower escalation rates, confirming that the LCI mechanism routes fewer queries to the cloud when the edge model is more competent. Conversely, Llama3.2 variants show notably higher escalation across both benchmarks, reflecting the lower competence scores assigned by the GWR network. While the per-model variation in escalation emerges from the learned competence estimates, the overall operating point remains governed by $\alpha$ and $LCI^{thr}$, which control how these estimates translate into routing decisions. In addition, it can be observed that the escalation rate reduction in the BFCL benchmark is more significant than in GeoEngine. This shows that ToolAssist identifies the simpler execution patterns in BFCL effectively while maintaining relative closer escalation rates in the more complex GeoEngine benchmark, where more queries are highly likely to require cloud assistance.

These results highlight an important property of ToolAssist: cost is not fixed, but \emph{adapts to both query complexity and model capability}. By adjusting the decision threshold (e.g., $LCI^{thr}$), the system can trade off between cost and performance, enabling flexible deployment for given application.

To further quantify the cloud escalation behavior in Fig.~\ref{fig:escalation_rate}, we evaluate whether escalated queries were actually necessary in ToolAssist$_{CT}$ by replaying them locally and measuring whether local execution would fail without cloud assistance. Around 57\% of cloud escalations in GeoEngine are necessary on average, ranging from 43\% for SmolLM3-3B to 76\% for Granite3.1-3B. In BFCL-v2, where queries are generally less sequentially constrained, the corresponding necessary escalation rate is lower at 21\% on average, ranging from 8\% for Qwen3-1.7B and Qwen3-4B to 53\% for Granite3.1-1B. We also measure missed necessary escalations, i.e., queries routed locally that would have benefited from cloud assistance. The missed escalation rate on average is 31\% in GeoEngine, with a minimum of 19\% for Qwen3-4B and a maximum of 45\% for Llama3.2-1B, while in BFCL-v2 they remain much lower at 5\% on average, ranging from 0.0\% for Qwen3-4B to 14\% for Llama3.2-1B. These results are consistent with the indirect evidence from Figs.~\ref{fig:eval:geotool}--\ref{fig:eval:gorilla} and Fig.~\ref{fig:escalation_rate}: models with stronger Baseline performance, such as Qwen3, are escalated less frequently, whereas Llama3.2, which is the weakest model family across the experiments, is escalated more often and also shows the highest missed local execution rate. At the same time, as shown in Fig.~\ref{fig:gwr-scores}, the CT configuration improves this behavior over time by better separating queries that can be handled locally from those that require cloud assistance. As discussed in Section~\ref{subsec:execution}, cloud escalations are needed when the predicted local execution is unlikely to be reliable.

Empirically, we observe two repeated patterns across both benchmarks: multi-step tool usage and limited example coverage for less frequent tools. The highest escalation rates occur for queries with the largest number of required steps, around 10 in GeoEngine and 4 in BFCL-v2, which also correspond to queries involving more unique tools, approximately 4--6 tools in GeoEngine and 2--3 tools in BFCL-v2. However, escalation is not determined only by the raw number of steps. In both benchmarks, some single-tool queries also show relatively high escalation rates because the corresponding tools have fewer example usage patterns in the dataset, which is an expected behavior when using trained prediction models. This indicates that escalation is influenced by both execution structure and tool coverage, rather than sequence length alone.

Overall, ToolAssist provides a principled mechanism to reduce cloud dependency while maintaining high task success, demonstrating that adaptive execution is key to achieving cost-efficient function calling on edge devices.

\newcommand{\costcell}[2]{\$#1~{\scriptsize #2}}

\begin{table}[htbp]
\centering
\small
\setlength{\tabcolsep}{5pt}
\renewcommand{\arraystretch}{1.15}
\caption{Relative Cost Index (RCI) on GeoEngine. Lower values are better.}
\label{tab:relative_cost_index_geoengine}
\rowcolors{3}{gray!8}{white}
\begin{tabular}{lccc}
\toprule
\textbf{Model} & \textbf{Minion\_S} & \textbf{ToolAssist$_{NCT}$} & \textbf{ToolAssist$_{CT}$} \\
\midrule
Granite3.1-1B & \$7.366 & \costcell{0.832}{\costImprovement{7.366}{0.832}} & \costcell{0.770}{\costImprovement{7.366}{0.770}} \\
Llama3.2-1B   & \$7.366 & \costcell{0.857}{\costImprovement{7.366}{0.857}} & \costcell{0.747}{\costImprovement{7.366}{0.747}} \\
Qwen3-1.7B    & \$7.366 & \costcell{0.571}{\costImprovement{7.366}{0.571}} & \costcell{0.523}{\costImprovement{7.366}{0.523}} \\
Granite3.1-3B & \$7.366 & \costcell{0.719}{\costImprovement{7.366}{0.719}} & \costcell{0.694}{\costImprovement{7.366}{0.694}} \\
Llama3.2-3B   & \$7.366 & \costcell{0.474}{\costImprovement{7.366}{0.474}} & \costcell{0.587}{\costImprovement{7.366}{0.587}} \\
SmolLM3-3B    & \$7.366 & \costcell{0.558}{\costImprovement{7.366}{0.558}} & \costcell{0.472}{\costImprovement{7.366}{0.472}} \\
Qwen3-4B      & \$7.366 & \costcell{0.598}{\costImprovement{7.366}{0.598}} & \costcell{0.557}{\costImprovement{7.366}{0.557}} \\
\bottomrule
\end{tabular}
\end{table}

\begin{table}[htbp]
\centering
\small
\setlength{\tabcolsep}{5pt}
\renewcommand{\arraystretch}{1.15}
\caption{Relative Cost Index (RCI) on BFCL. Lower values are better.}
\label{tab:relative_cost_index_gorilla}
\rowcolors{3}{gray!8}{white}
\begin{tabular}{lccc}
\toprule
\textbf{Model} & \textbf{Minion\_S} & \textbf{ToolAssist$_{NCT}$} & \textbf{ToolAssist$_{CT}$} \\
\midrule
Granite3.1-1B & \$16.918 & \costcell{1.376}{\costImprovement{16.918}{1.376}} & \costcell{1.132}{\costImprovement{16.918}{1.132}} \\
Llama3.2-1B   & \$16.918 & \costcell{2.345}{\costImprovement{16.918}{2.345}} & \costcell{3.411}{\costImprovement{16.918}{3.411}} \\
Qwen3-1.7B    & \$16.918 & \costcell{1.824}{\costImprovement{16.918}{1.824}} & \costcell{1.683}{\costImprovement{16.918}{1.683}} \\
Granite3.1-3B & \$16.918 & \costcell{1.820}{\costImprovement{16.918}{1.820}} & \costcell{1.166}{\costImprovement{16.918}{1.166}} \\
Llama3.2-3B   & \$16.918 & \costcell{3.863}{\costImprovement{16.918}{3.863}} & \costcell{4.433}{\costImprovement{16.918}{4.433}} \\
SmolLM3-3B    & \$16.918 & \costcell{1.506}{\costImprovement{16.918}{1.506}} & \costcell{1.347}{\costImprovement{16.918}{1.347}} \\
Qwen3-4B      & \$16.918 & \costcell{1.803}{\costImprovement{16.918}{1.803}} & \costcell{1.732}{\costImprovement{16.918}{1.732}} \\
\bottomrule
\end{tabular}
\end{table}

\section{Discussion}\label{sec:discussion}

While the experimental results demonstrate consistent improvements, several aspects require careful consideration when interpreting these findings. The following points highlight limitations, future directions, and implications for edge-cloud collaboration in function calling.

\paragraph{Scalability beyond moderate tool pools}\label{subsec:discussion}
The benchmarks used in this work contain around 50 tools each, which is consistent with practical edge applications that often operate with a few tens of domain-specific tools~\cite{li2024agent,antonopoulos2025agile}. This allows us to evaluate ToolAssist under distinct execution patterns while keeping the setting representative of domain-focused edge deployments. Scaling of tool pools would primarily affect the prediction stage: the T5-small sequence predictor would need to generate over a much larger tool vocabulary, and the multi-label tool-set predictor would operate over a higher-dimensional label space. In contrast, the GWR-based competence model is less directly affected by tool-pool size because it relies on binary execution feedback rather than explicit tool identities. Therefore, extending ToolAssist to cloud-scale tool pools may require slightly complex predictors with architectures designed for larger output spaces. Evaluating these extensions on larger tool pools remains an important direction for future work.

\paragraph{Privacy considerations}
In $Cloud_{Assisted}$ mode, the query and associated tool definitions are transmitted to the cloud for plan generation. While ToolAssist's design ensures that no intermediate execution states or tool outputs leave the edge device, the query content itself may contain sensitive information in domains such as healthcare or finance. For privacy-critical deployments, the system can be configured to operate in $Local_{Only}$ mode at the cost of reduced accuracy on complex queries. Alternatively, techniques such as query abstraction, where the semantic intent is transmitted without verbatim content~\cite{edemacu2025privacy}, could be explored to preserve privacy while retaining the benefits of cloud-assisted planning.

\paragraph{Model suitability for edge function calling}

Although ToolAssist improves all evaluated models, the Llama3.2 variants remain less successful than similarly sized models despite receiving more cloud assistance. This suggests that their primary bottleneck shifts from \emph{what to call} to \emph{how to call it}, including argument formatting, dependency handling, and adherence to tool constraints. Because current cloud assistance only refines the tool sequence and set, ToolAssist cannot fully compensate for weak edge-side execution. Future work could use QPP feedback to identify \emph{correct plan, failed execution} cases and selectively offload their execution.

\paragraph{Edge model updates and cold-start behavior}
When the edge LLM is replaced or updated, the GWR competence model retains success statistics that reflect the behavior of the previous model. Since the Query Performance Tracker operates continuously, it will gradually adapt to the new model's capabilities through its feedback loop. However, during this transition period, routing decisions may be suboptimal, as the competence estimates lag behind the actual model behavior. The duration of this adaptation depends on the buffer size $L$ and the rate at which new observations accumulate. In practice, re-running the offline pre-evaluation (Section~\ref{subsec:QPP}) with the updated model would accelerate convergence, though the tracker's online mechanism provides a fallback that avoids requiring this step for every model update.

\section{Conclusion}\label{sec:conclusion}

This paper introduced ToolAssist, an adaptive runtime system for edge-first function calling that addresses the limitations of both edge-only and cloud-dependent approaches. By combining structured tool sequence prediction with a competence-aware decision mechanism and continuous runtime updates, ToolAssist enables the system to dynamically determine when local execution is sufficient and when cloud assistance is necessary. Unlike prior work that relies on static configurations or fixed offloading policies, ToolAssist operates as a closed-loop system that adapts to query complexity and model behavior over time. Experimental results across multiple benchmarks and edge-scale LLMs show that ToolAssist consistently improves success rate, correctness, latency, and cost efficiency, while significantly reducing reliance on cloud resources. Overall, this work demonstrates that treating function calling as an adaptive runtime problem, rather than a fixed orchestration task, is essential for achieving efficient and scalable deployment of agentic LLM systems on resource-constrained edge devices.
\section{Acknowledgement}
This work is supported by grant NSF CCF 2324854. Any opinions, findings, and conclusions or recommendations expressed in this material are those of the authors and do not necessarily reflect the views of the National Science Foundation.

OpenAI GPT-5.6-Sol was used to improve grammar, language, and clarity of the manuscript. The authors independently reviewed and verified all the content refined by the Language Model.

\bibliographystyle{IEEEtran}
\bibliography{ref}
\vfill
\end{document}